\pdfoutput=1
\documentclass[conference,9pt]{IEEEtran}
\IEEEoverridecommandlockouts
\usepackage{amsmath,amssymb}
\usepackage{booktabs,tabularx,multirow}
\usepackage{algorithm}
\usepackage[noend]{algpseudocode}
\usepackage{graphicx}
\usepackage{xcolor}
\usepackage{tikz}
\usepackage{pgfplots}
\pgfplotsset{compat=1.17}
\usepackage{adjustbox}
\usetikzlibrary{arrows.meta,positioning,fit,backgrounds,calc,shapes.misc}
\usepackage{cite}
\usepackage[normalem]{ulem}
\usepackage[colorlinks=true,linkcolor=blue,citecolor=blue,urlcolor=blue]{hyperref}
\newcommand{\todo}[1]{}

\newcommand{\deleq}[1]{}

\newcommand{\sys}{StimForge}

\begin{document}
\bstctlcite{IEEEexample:BSTcontrol}

\title{\sys: Branched Simulator-in-the-Loop\\Reinforcement Learning for Coverage Closure}
\author{\IEEEauthorblockN{Armin Abdollahi, Negin Ashrafi, Mehdi Kamal, Massoud Pedram}
\IEEEauthorblockA{University of Southern California\\Los Angeles, CA, USA\\
\{arminabd, ashrafin, mehdi.kamal, pedram\}@usc.edu}}
\maketitle

\begin{abstract}
Coverage closure, i.e., writing and refining stimulus until the coverage of a design under test reaches its target, remains one of the most labor-intensive steps of hardware verification.
Language models trained with reinforcement learning (RL) on simulator feedback can now write and refine testbenches, but standard RL samples independent closure runs, which spends the simulation budget uniformly and credits every testbench of a run with its final outcome alone.
We present \sys{}, a simulator-in-the-loop RL method that reads the coverage report to decide where to spend simulations: closure runs are branched at the iterations where coverage stalls, and rewards are normalized over the whole branched tree, so that each shared testbench is credited with the outcomes of all runs that pass through it.
\sys{} is model-agnostic, uses a fixed budget of at most 66 simulations per training design, and keeps the inference cost of the base model.
Applied on top of eight open models of up to 30B parameters, \sys{} improves every model on CVDP-ECov: Pass@1 rises by 3.3 to 10.4 points (6.6 on average) and Cov@1 by 5.4 points on average.
On the strongest 4B testbench model, Pass@1 rises from 69.2\% to 76.4\% and Cov@1 from 90.4\% to 92.1\%.
At an equal simulation budget, stall-guided branching reaches 76.4\% Pass@1, against 71.6\% for independent runs and 73.3\% to 74.5\% for random, token-entropy and lowest-coverage branching.
Tree-relative credit outperforms per-run credit by 4.1 points, and the two components are complementary, more than doubling the gain of stall-guided over random branching.
\end{abstract}

\section{Introduction}
\label{sec:intro}

Functional verification consumes a large share of the hardware design cycle, and coverage closure is at its core: a verification engineer writes directed stimulus, simulates it, reads which statements, branches, toggles and FSM states remain uncovered, and refines the stimulus until the coverage target is met.
Each iteration requires a simulation, and closing the last coverage holes, e.g., corner cases and deep FSM states, often takes the most iterations.
Coverage-directed test generation has long tried to automate this loop with Bayesian networks, genetic algorithms and other learners~\cite{fine2003cdg,ioannides2012cdg}, but these methods tune the parameters of a constrained-random generator and must be re-engineered for every design and testbench environment.

Large language models (LLMs) now assist across the hardware flow.
They generate RTL from specifications~\cite{liu2024rtlcoder,zhao2024codev,zhu2025codevr1}, coordinate multi-agent design flows~\cite{ho2025verilogcoder,zhao2024mage,abdollahi2026hdlforge}, and predict power, performance and area directly from hardware code~\cite{fang2023masterrtl,abdollahi2026rocketppa}.
On the verification side, LLMs write assertions~\cite{fang2024assertllm} and testbenches~\cite{qiu2024autobench}, and early work prompts them with coverage feedback to steer stimulus~\cite{zhang2023llm4dv,ma2024verilogreader}.
Training-based methods followed: LLM4Cov~\cite{zhang2026llm4cov} distills execution-validated refinement traces into a 4B testbench model, TB or Not TB~\cite{nadimi2025tbnottb} applies coverage-driven preference optimization, and CHORUS~\cite{chorus2026} trains several RL experts and consolidates them.
RL with simulator feedback is attractive because the reward is measured, not predicted: a testbench either compiles and covers bins in the simulator or it does not.
Judgments generated by an LLM, in contrast, can follow a conclusion attributed to the model in its prompt rather than the evidence~\cite{ashrafi2026mutation}.
Unlike functional-correctness rewards for RTL generation, which require a reference design or a golden testbench, coverage is computed from the design under test (DUT) alone, so any RTL corpus becomes training data.

Two properties of coverage closure make standard RL inefficient.
First, the simulator is the expensive resource, yet group-based RL such as GRPO~\cite{shao2024deepseekmath} samples independent closure runs and spends the same number of simulations on runs that close quickly as on runs that stall.
In particular, the iterations at which closure stalls, which decide whether the target is met, receive no more samples than any other.
Second, credit is assigned per run: if an initial testbench reaches 85\% coverage and its refinement fails to compile, the run scores zero and the strong initial testbench is penalized as much as the broken refinement.
Tree-structured rollouts from general agentic RL~\cite{ji2025treegrpo,zong2026at2po} address the second problem by branching runs at shared states, but they choose where to branch at random or from the model's own token entropy, ignoring the most informative signal that verification provides: the coverage report.

\sys{} closes this gap with a simple observation: a refinement that left coverage flat, or broke the testbench, is exactly where an alternative refinement is informative.
\sys{} therefore branches closure runs at coverage-stalled iterations, as reported by the simulator, and normalizes rewards over the resulting tree, so that a testbench shared by several runs is credited with all of their outcomes.
The policy is then updated with a standard RL objective.
The tree is used only during training; at evaluation the policy performs a single closure run, so the trained model has the same inference cost as its base model.
Because \sys{} requires only a policy that writes testbenches and a simulator that reports coverage, it applies to any testbench-writing LLM, from general and code models to RTL- and testbench-specialized ones.

We apply \sys{} on top of eight open models of up to 30B parameters and evaluate them on CVDP-ECov~\cite{pinckney2025cvdp,zhang2026llm4cov} with the original Cadence Xcelium and IMC protocol, the same flow that computes the training reward.
\sys{} improves every model, by 6.6 Pass@1 points on average, and raises the strongest 4B testbench model from 69.2\% to 76.4\% Pass@1.

Our contributions are:
\begin{itemize}
\item \textbf{Coverage-stall-guided branching with tree-relative credit}: a rollout rule that spends simulations where the coverage report shows that closure has stalled, to our knowledge the first RL rollout rule driven by simulator coverage feedback, combined with a group-relative advantage normalized over all closure runs of a design, which turns each stall branch into credit for the testbenches that led to the stall, without a value model.
\item \textbf{A model-agnostic evaluation}: applied on top of eight open models of up to 30B parameters from four training lineages, \sys{} improves every model on CVDP-ECov, by 6.6 Pass@1 points on average, and raises the strongest 4B testbench model from 69.2\% to 76.4\%.
\item \textbf{A controlled analysis at an equal simulation budget} that varies the branching rule (five rules) and the credit rule (three rules): stall-guided branching outperforms random, entropy and lowest-coverage branching, tree-relative normalization outperforms per-run and intra+inter-tree credit, and the two components are complementary.
\end{itemize}

\section{Related Work}
\label{sec:related}

Benchmarks such as VerilogEval~\cite{liu2023verilogeval} and RTLLM~\cite{lu2024rtllm} established specification-to-RTL evaluation, and supervised fine-tuning on synthesized or augmented corpora improved open models~\cite{liu2024rtlcoder,zhao2024codev,cui2024origen,liu2025craftrtl}.
RL with execution feedback further improved Verilog generation, using equivalence checking~\cite{zhu2025codevr1} or testbench outcomes~\cite{wang2025verireason} as rewards.
Agentic flows decompose design into planning, generation and debugging~\cite{ho2025verilogcoder,zhao2024mage}, and HDLForge~\cite{abdollahi2026hdlforge} escalates from small to large models only when needed.
Beyond functional correctness, learned models estimate quality of results before synthesis~\cite{fang2023masterrtl}, a unified LLM predicts power, performance and area directly from hardware code~\cite{abdollahi2026rocketppa}, and TimingLLM~\cite{abdollahi2026timingllm} predicts post-synthesis slack directly from Verilog.
These works treat the design as the output; \sys{} instead generates stimulus for a given design, where the reward comes from coverage rather than from functional equivalence.

Classical coverage-directed test generation adapts the bias of a constrained-random generator from coverage feedback~\cite{fine2003cdg,ioannides2012cdg}.
With LLMs, AssertLLM~\cite{fang2024assertllm} generates assertions from specifications, UVLLM~\cite{hu2024uvllm} automates RTL verification and repair, and AutoBench~\cite{qiu2024autobench} generates functional testbenches.
LLM4DV~\cite{zhang2023llm4dv} and VerilogReader~\cite{ma2024verilogreader} prompt LLMs with coverage feedback to produce stimulus, without updating the model.
Activation steering changes behavior without training but is fragile~\cite{azizi2026sharp}; \sys{} instead updates the policy from measured coverage.
The CVDP benchmark~\cite{pinckney2025cvdp} extends evaluation to verification tasks, including testbench stimulus generation.

LLM4Cov~\cite{zhang2026llm4cov} samples several refinements from the lowest-coverage state and keeps the best one as supervised data, and introduces the CVDP-ECov benchmark used here.
TB or Not TB~\cite{nadimi2025tbnottb} builds coverage-ranked preference pairs for direct preference optimization.
CHORUS~\cite{chorus2026} trains RL experts from staged supervised checkpoints, refining the lowest-coverage candidate of each group, and consolidates them through merging or distillation.
These methods differ in their training pipelines, while \sys{} changes how RL rollouts are collected; it is complementary to them and could serve as the RL stage of such pipelines.

Group-based RL~\cite{shao2024deepseekmath,guo2025deepseekr1,yu2025dapo} samples independent responses per prompt.
Tree-structured rollouts share prefixes to obtain more samples per generated token and finer credit: TreeRL~\cite{hou2025treerl} branches reasoning chains at high-entropy tokens, and ARPO~\cite{dong2025arpo} adapts its branching to entropy after tool calls.
For multi-turn agents, Tree-GRPO~\cite{ji2025treegrpo} branches trajectories at random nodes and derives group-relative advantages within and across trees, and AT$^2$PO~\cite{zong2026at2po} branches at turns of high token entropy.
All of these choose branch points from the trajectory or the model, whereas \sys{} chooses them from the simulator's coverage report, which the policy cannot influence.

\section{Methodology}
\label{sec:method}

Coverage closure is an iterative loop: a verification engineer writes directed stimulus, simulates it, reads the coverage report, and refines the stimulus toward the remaining holes.
\sys{} trains a language model to run this loop itself, with every reward taken from a real simulation of the DUT (Fig.~\ref{fig:overview}).
We define the closure environment (Sections~\ref{sec:task}--\ref{sec:env}) and the two challenges it poses to reinforcement learning (RL) (Section~\ref{sec:why}).
\sys{} answers them with \emph{coverage-stall-guided branching}, which spends additional simulations where the coverage report shows that closure has stalled (Section~\ref{sec:tree}), and a \emph{tree-normalized advantage}, under which a testbench shared by several closure runs is credited with all of their outcomes (Section~\ref{sec:credit}); the policy is then updated with a standard RL objective (Section~\ref{sec:loss}).
\sys{} is model-agnostic: it requires only a policy that writes testbenches and a simulator that returns a coverage report.

\definecolor{cPol}{HTML}{2F5D8A}
\definecolor{cSim}{HTML}{3C7A3C}
\definecolor{cFb}{HTML}{8A6A1F}
\definecolor{cFork}{HTML}{C0392B}
\definecolor{cVal}{HTML}{1F6FB2}
\definecolor{cUpd}{HTML}{6C3483}
\begin{figure*}[t]
\centering
\begin{adjustbox}{width=\textwidth}
\begin{tikzpicture}[
  font=\scriptsize,
  >={Stealth[length=4pt]},
  box/.style={draw, rounded corners=2pt, align=center, inner sep=3pt, line width=0.6pt},
  it/.style={draw=black!70, fill=white, rounded corners=1.5pt, minimum width=24pt, minimum height=11pt, inner sep=1pt, line width=0.6pt, font=\tiny},
  st/.style={it, draw=cFork, line width=1.3pt},
  br/.style={it, draw=cFork, fill=cFork!10, dashed},
  leaf/.style={rectangle, draw=black!60, fill=black!5, minimum width=20pt, minimum height=9pt, inner sep=1pt, font=\tiny},
  edge/.style={->, black!70, line width=0.6pt},
  forkedge/.style={->, cFork, dashed, line width=0.8pt},
  val/.style={->, cVal, line width=0.8pt},
  panel/.style={font=\footnotesize\bfseries, anchor=north west, align=left},
]

\node[panel] at (-0.1,0.6) {(a) Closure run: policy with the simulator in the loop};

\node[box, fill=black!4] (prompt) at (2.0,-0.45)
  {\textbf{Design prompt} $x_d$: spec $s_d$, RTL $R_d$,\\output format, $\le$2 refinements};

\node[box, draw=cUpd, fill=cPol!8, line width=1.0pt] (pol) at (2.0,-1.75)
  {\textbf{Policy} $\pi_\theta$ \textcolor{cUpd}{(trained)}\\any testbench-writing LLM};

\node[box, draw=cPol, fill=white] (tb) at (6.1,-1.75)
  {\textbf{Testbench} $\tau_k$\\\texttt{module} + \texttt{initial} blocks};

\node[box, draw=cSim, fill=cSim!8] (sim) at (6.1,-3.35)
  {\textbf{Coverage grader}\\compile $\rightarrow$ simulate $\rightarrow$ coverage\\DUT only: block, expr., toggle, FSM};

\node[box, draw=cFb, fill=cFb!8] (fb) at (1.85,-3.35)
  {\textbf{Coverage report} $\rho_k=(\phi_k,\mathbf{c}_k)$\\flow status, per-metric coverage};

\draw[edge] (prompt) -- (pol);
\draw[edge] (pol) -- node[above]{$\tau_k$} (tb);
\draw[edge] (tb) -- (sim);
\draw[edge] (sim) -- node[above]{$\rho_k$} (fb);
\draw[edge] (fb) -- node[right, align=left]{refine: $S_{k+1}$\\only if $k<3$} (pol);

\node[box, fill=black!4] (rew) at (3.95,-4.7)
  {\textbf{Reward} on the last testbench $\tau_\star$:\\
   $r=0$ if no compile;\; $\tfrac12(1{+}C)$ if $C{<}0.9$;\; $1.2{+}3(C{-}0.9)$ if $C{\ge}0.9$};
\draw[edge] (sim.south) -- node[right, font=\tiny, align=left]{last testbench\\($k{=}3$ or closed)} (sim.south |- rew.north);

\node[draw=black!40, dashed, rounded corners=2pt, align=left, font=\scriptsize, inner sep=3pt, anchor=north west] at (-0.1,-5.1)
  {\textbf{Evaluation:} the trained $\pi_\theta$ runs \emph{one} closure run per attempt\\
   (no tree, no branching, no reward).};

\begin{scope}[xshift=8.85cm]
\node[panel] at (-0.1,0.6) {(b) Training rollout: branched closure runs};

\node[it, fill=black!10, minimum width=14pt] (root) at (3.3,-0.35) {$x_d$};

\node[it] (a1) at (0.55,-1.2) {60\%};
\node[st] (a2) at (0.0,-2.05) {61\%};
\node[it] (a3) at (0.0,-2.9) {62\%};
\node[br] (a2b) at (1.1,-2.05) {78\%};
\node[it] (a3b) at (1.1,-2.9) {93\%};
\node[leaf] (la)  at (0.0,-3.6) {0.81};
\node[leaf] (lab) at (1.1,-3.6) {1.29};

\node[it] (b1) at (2.85,-1.2) {85\%};
\node[st] (b2) at (2.3,-2.05) {fail};
\node[it] (b3) at (2.3,-2.9) {fail};
\node[br] (b2b) at (3.4,-2.05) {90\%};
\node[it] (b3b) at (3.4,-2.9) {96\%};
\node[leaf] (lb)  at (2.3,-3.6) {0};
\node[leaf] (lbb) at (3.4,-3.6) {1.38};

\node[it] (c1) at (4.75,-1.2) {70\%};
\node[it] (c2) at (4.75,-2.05) {100\%};
\node[leaf] (lc) at (4.75,-2.75) {1.50};

\node at (6.15,-1.2) {$\cdots$};
\node[font=\tiny\bfseries, text=black!60, anchor=west] at (c1.east) {\,run C};
\foreach \n/\l in {a1/A,b1/B}
  \node[font=\tiny\bfseries, text=black!60, anchor=east] at (\n.west) {run \l\,};
\node[font=\tiny, text=black!60] at (6.15,-1.5) {$M{=}10$};

\foreach \u/\v in {root/a1,a1/a2,a2/a3,a2b/a3b,root/b1,b1/b2,b2/b3,b2b/b3b,root/c1,c1/c2}
  \draw[edge] (\u) -- (\v);
\draw[forkedge] (a1) -- (a2b);
\draw[forkedge] (b1) -- (b2b);
\foreach \u/\v in {a3/la,a3b/lab,b3/lb,b3b/lbb,c2/lc}
  \draw[black!50, line width=0.5pt] (\u) -- (\v);

\node[font=\tiny, text=cFork, anchor=south] at ($(a2.north)+(-0.25,0.02)$) {stall};
\node[font=\tiny, text=cFork, anchor=south] at ($(b2.north)+(-0.25,0.02)$) {stall};

\node[font=\scriptsize, text=black!70, anchor=north west, align=left] at (-0.25,-4.0)
  {box = coverage of a testbench;\; gray = leaf reward $r$\\
   \textcolor{cFork}{bold red} = stalled: $C{<}1$, $\Delta C{\le}\delta$\\
   \textcolor{cFork}{red dashed} = branch: new testbench from the same $S_n$\\
   $K{=}6$ stalled iterations branched per round,\\
   $L{=}2$ rounds $\Rightarrow$ 22 leaves, $\le$66 simulations};
\end{scope}

\begin{scope}[xshift=15.8cm]
\node[panel] at (-0.1,0.6) {(c) Tree-normalized advantage and update};

\node[box, fill=black!4] (c_r) at (2.3,-0.35) {22 leaf rewards $r$ per design};
\node[box, fill=black!4] (c_z) at (2.3,-1.15) {z-score over all runs of the tree\;(Eq.~\ref{eq:z})};
\node[box, draw=cVal, fill=cVal!8] (c_k) at (2.3,-2.15)
  {\textcolor{cVal}{\textbf{advantage} $\hat A_j$} on testbench tokens of run $j$\\
   shared testbench: sum of $\hat A_j$ of its runs\\
   e.g.\ 85\%: $\hat A_{\text{fail}}+\hat A_{\text{alt}}$};
\node[box, draw=cUpd, fill=cUpd!8, line width=1.0pt] (c_u) at (2.3,-3.55)
  {\textcolor{cUpd}{\textbf{RL update of} $\pi_\theta$} (Eq.~\ref{eq:obj})\\
   DAPO: clip-higher, dynamic sampling, no KL,\\
   testbench tokens only};

\draw[edge] (c_r) -- (c_z);
\draw[edge] (c_z) -- (c_k);
\draw[edge] (c_k) -- (c_u);
\end{scope}

\draw[edge, line width=0.9pt] (15.0,-2.0) -- node[above, font=\tiny]{runs} (15.75,-2.0);

\draw[->, cUpd, line width=1.2pt] (c_u.south) -- (c_u.south |- 0,-6.0) -- node[pos=0.5, below, font=\scriptsize]
  {\textbf{updated $\theta$} $\rightarrow$ next training step (new batch of designs)} (-0.35,-6.0) |- (pol.west);

\draw[black!25, line width=0.5pt] (8.15,0.6) -- (8.15,-5.8);
\draw[black!25, line width=0.5pt] (15.4,0.6) -- (15.4,-5.8);
\end{tikzpicture}
\end{adjustbox}
\caption{\sys{} training loop.
(a)~A closure run: the policy $\pi_\theta$ writes a full testbench, a coverage tool simulates it on the DUT and returns a coverage report, and the policy refines the stimulus at most twice; only the last testbench is rewarded.
(b)~During training, closure runs of each design are branched where coverage stalls: a refinement that left coverage flat (run~A) or broke the flow (run~B) is rewritten from the same closure state.
(c)~Leaf rewards are normalized over the runs of the tree, every testbench token of a run receives its advantage, so a testbench shared by several runs is credited with all of their outcomes, and $\pi_\theta$ is updated with DAPO; the updated policy generates the next step's runs.
The tree exists only in training; at evaluation the trained policy performs a single closure run.}
\label{fig:overview}
\end{figure*}
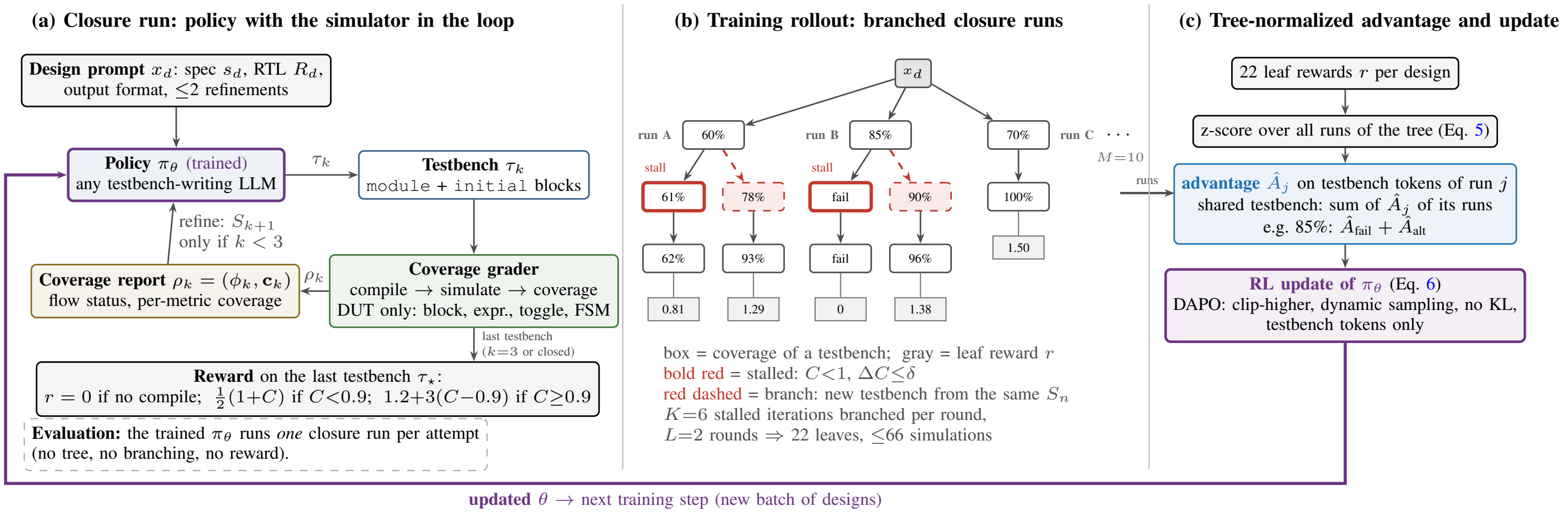

\subsection{Coverage Closure as a Sequential Decision Process}
\label{sec:task}

A design $d=(s_d,R_d)$ consists of a specification $s_d$ and its RTL $R_d$, both visible to the model.
The model writes a SystemVerilog testbench $\tau$: a plain \texttt{module} that instantiates the DUT and drives it from \texttt{initial} blocks, without UVM or cocotb.
The testbench supplies stimulus only, without checkers, so its quality is structural and is measured by the overall coverage $C(\tau;R_d)\in[0,1]$ (Section~\ref{sec:grader}).
In evaluation, a design typically counts as passed when $C(\tau;R_d)\ge\gamma_d$, where $\gamma_d$ is a per-design coverage target.

Coverage holes are visible only after simulation, so we model closure as a run of iterations.
Let $x_d$ be the design prompt, and let the \emph{closure state} $S_k$ collect $x_d$ and all testbenches and coverage reports before iteration $k$, with $S_1=x_d$.
At iteration $k$ the policy $\pi_\theta$ writes a testbench response $\tau_k$, and the simulation and coverage tool $\mathrm{Sim}$ returns the coverage report $\rho_k$:
\begin{equation}
  \begin{gathered}
  \tau_k\sim\pi_\theta(\cdot\mid S_k),\qquad
  \rho_k=\mathrm{Sim}(\tau_k;R_d)=(\phi_k,\mathbf{c}_k),\\
  S_{k+1}=S_k\oplus\tau_k\oplus\rho_k ,
  \end{gathered}
  \label{eq:episode}
\end{equation}
where $\phi_k$ is the flow status, including the failing stage if any, and $\mathbf{c}_k$ is the per-metric coverage.
A closure run has at most $T=3$ iterations, an initial testbench and two refinements; only its last testbench $\tau_\star$ is graded, both in training and in evaluation.

\subsection{Coverage Grader}
\label{sec:grader}

The grader compiles and simulates a testbench with a coverage-instrumented simulator (Section~\ref{sec:setup}).
Coverage is collected on DUT modules only, including parameter-specialized copies, so a testbench cannot raise its score by covering its own logic.
The grader reports \emph{block} (line and branch), \emph{expression}, \emph{toggle} and \emph{FSM} coverage; a toggle bin is one DUT bit, hit only if both its $0\!\to\!1$ and $1\!\to\!0$ transitions are observed.
Let $\mathcal{M}(R)$ be the metrics present in design $R$, $B_m(R)$ the coverage bins of metric $m$ in the DUT hierarchy, and $H_m(\tau;R)\subseteq B_m(R)$ the bins hit when $\tau$ is simulated.
The per-metric coverage $c^m=|H_m|/|B_m|$ forms the vector $\mathbf{c}$, and the overall coverage is its mean over the metrics present,
\begin{equation}
  C(\tau;R)=\frac{1}{|\mathcal{M}(R)|}\sum_{m\in\mathcal{M}(R)}\frac{|H_m(\tau;R)|}{|B_m(R)|},
  \label{eq:cov}
\end{equation}
the standard ``Overall Average'' of coverage tools.
A testbench that fails to compile, exceeds the time limit, or produces no DUT coverage receives $C=0$.

\subsection{Closure Environment and Coverage Reward}
\label{sec:env}

The policy $\pi_\theta$ can be any language model that writes testbenches, e.g., a pretrained or supervised fine-tuned code model; the environment keeps the initial model's prompt and output format, so RL starts from its existing closure skill.
The prompt $x_d$ holds the specification, the RTL and the output format of the initial model, plus a note that the testbench will be simulated, up to two refinements are allowed, and only the last testbench is graded.
A response that ends its turn with a fenced code block is a testbench submission, so no tool-call tags are introduced.
The grader returns $\rho_k$ as text: the flow status, the per-metric coverage and the refinement instructions, the summary a verification engineer reads before writing the next directed test; evaluation returns the same report.
A closure run ends when $C(\tau_k;R_d)=1$, after two refinements, or when the policy stops submitting testbenches.
Each simulation runs with a 30\,s timeout and memory limits, and results are cached by a hash of the testbench source.

The reward is outcome-only and is computed from the last testbench of the run:
\begin{equation}
   r(\tau_\star)=\begin{cases}
    0 & \tau_\star \text{ does not compile},\\
    \tfrac{1}{2}\big(1+C\big) & C<\gamma,\\
    r_\gamma+(r_{\max}-r_\gamma)\,\dfrac{C-\gamma}{1-\gamma} & C\ge\gamma,
  \end{cases}
  \label{eq:reward}
\end{equation}
where $C=C(\tau_\star;R_d)$, $\gamma=0.9$ is a single, design-independent closure threshold, and $r_\gamma=1.2$, $r_{\max}=1.5$.
The reward thus has three regions: $r=0$ for a testbench that does not compile, $r\in[0.5,0.95)$ below the threshold, and $r\in[1.2,1.5]$ at or above it.
Any compiling testbench ranks above any testbench that does not compile, mirroring the verification flow, in which coverage exists only after compilation; below $\gamma$, every additional covered bin raises the reward, so incremental closure progress is rewarded.
The jump at $\gamma$ marks closure-level coverage, as at coverage sign-off, where a target is either met or missed.
Above $\gamma$ the slope is $(r_{\max}-r_\gamma)/(1-\gamma)=3$, six times the slope below it, because the last coverage holes, i.e., corner cases, deep FSM states and rarely toggled bits, are the hardest to close, and the reward should keep separating testbenches that all pass the threshold.
The reward is read from the simulator's coverage database, never from text produced by the policy.
Because only $\tau_\star$ counts, a refinement that breaks compilation forfeits all coverage reached earlier, so the policy must learn to refine stimulus without breaking its testbench.

\subsection{Challenges of Learning Coverage Closure}
\label{sec:why}

The first challenge is the simulation budget (C1). Each closure run costs up to $T$ simulator invocations, and RL needs many runs per design.
Independent runs spend this budget uniformly, on runs that close quickly as much as on runs that stall; as in coverage-directed test selection, the informative simulations are those that try an alternative where closure is stuck.

The second challenge is coverage attribution (C2). Group-based RL such as GRPO~\cite{shao2024deepseekmath} samples independent closure runs per design and gives every iteration of a run the same credit.
If an initial testbench reaches 85\% coverage and its refinement fails to compile, the run scores $r=0$, and the 85\% testbench is penalized as strongly as the broken refinement.
Independent runs differ from the first testbench on, so no pair of them isolates the effect of one refinement.
A fair comparison requires two refinements written for the same closure state $S_k$, as a verification engineer compares two candidate directed tests for the same coverage holes; branching a run at a shared state produces exactly such pairs.

\subsection{Coverage-Stall-Guided Branching}
\label{sec:tree}

For each training design, \sys{} grows a closure tree $\mathcal{T}_d$ of closure runs, a form of tree-structured rollout also used in agentic RL~\cite{ji2025treegrpo,zong2026at2po}.
The root is $x_d$, each node $n$ is one closure iteration $(\tau_n,\rho_n)$, and the path from the root defines the closure state $S_n$.
Nodes are whole iterations because the simulator reports coverage only for a complete testbench.
The tree exists only during training; at evaluation the trained policy performs a single closure run per attempt.
The tree starts from $M=10$ independent closure runs, which, like regression seeds, measure the spread of closure outcomes on the design, and is then branched in $L=2$ rounds.

The branching rule decides where the simulation budget is spent, and \sys{} reads it from the coverage report.
For iteration $n$, let $p(n)$ be the preceding iteration of the same run, with $C(\tau_{p(n)};R_d)=0$ for the first iteration, and define
\begin{equation}
  \begin{gathered}
  \Delta(n)=C(\tau_n;R_d)-C(\tau_{p(n)};R_d),\\
  \mathrm{stall}(n)=\mathbf{1}\big[\,C(\tau_n;R_d)<1 \,\wedge\, \Delta(n)\le\delta\,\big],
  \end{gathered}
  \label{eq:stall}
\end{equation}
with tolerance $\delta=0.01$, i.e., one coverage point.
An iteration stalls when holes remain open and the refinement raised coverage by at most $\delta$, including a refinement that breaks the flow.
The test uses $C<1$ rather than the reward threshold $\gamma$ because the reachable coverage of a design is unknown: dead or defensive RTL, unreachable FSM states, and constant or parameter-disabled signals can make 100\% unattainable.
In each round, the $K=6$ stalled iterations with the lowest coverage are selected; if fewer than $K$ iterations stall, the remaining branches are placed at randomly chosen non-stalled iterations, so the per-design budget stays fixed. For each selected iteration, an alternative testbench is generated from the same closure state $S_n$ and the run continues with the simulator in the loop until it ends.
The alternative inherits $S_n$ verbatim, like restoring a simulation checkpoint, so only its new testbenches are simulated.
Each tree yields $M+LK=22$ closure runs and costs at most $T(M+LK)=66$ simulator invocations, a fixed per-design budget like a regression budget (C1).

A stalled iteration is exactly the case of (C2): a refinement written for a known set of holes failed to close them, so an alternative from the same state $S_n$ tests whether different stimulus would have.
Random branching~\cite{ji2025treegrpo} spends simulations on iterations that already make progress, and branching on the model's token entropy~\cite{zong2026at2po} cannot identify stalls, because a policy can be confident in a refinement that adds no coverage.
The stall signal is computed by the simulator and cannot be produced by the policy.

\subsection{Tree-Normalized Advantage}
\label{sec:credit}

Each leaf $j$, a complete closure run, is scored by Eq.~\eqref{eq:reward}, $r_j=r(\tau_\star^{(j)})$, and the scores are normalized over all closure runs of the same tree,
\begin{equation}
  \hat A_j=\frac{r_j-\bar r_d}{\varsigma_d+\epsilon},
  \label{eq:z}
\end{equation}
where $\bar r_d$ and $\varsigma_d$ are the mean and standard deviation of the $M+LK$ run scores of design $d$; this removes the differences in attainable coverage between designs, e.g., between a small combinational block and a deep pipeline.
This is the group-relative normalization of GRPO~\cite{shao2024deepseekmath} and Tree-GRPO~\cite{ji2025treegrpo}; what \sys{} sets is its scope, all closure runs of a design rather than the siblings of one branch or the subtree of one root run, and Section~\ref{sec:results} shows that this scope matters.
Every testbench token of run $j$ receives $\hat A_j$.
Because a run contains every testbench on its path from the root, a testbench $\tau_n$ shared by several runs receives the advantages of all of them, so its total credit reflects the closure that its refinements reach (C2).
In the 85\% example, the initial testbench collects both the negative advantage of the broken run and the positive advantage of an alternative refinement written for the same coverage report, whereas the broken refinement receives only its own negative advantage.
No value estimate or backup is needed: credit for earlier testbenches follows from the tree structure itself.
If all runs of a design reach the same reward, then $\varsigma_d=0$ and the design carries no gradient (Section~\ref{sec:data}).

\subsection{Policy Update}
\label{sec:loss}

The policy is updated with DAPO~\cite{yu2025dapo}, a standard clipped policy-gradient objective, over the closure runs $\mathcal{B}$ of the step:
\begin{equation}
  \begin{split}
  \mathcal{J}(\theta)&=\frac{1}{N}\sum_{j\in\mathcal{B}}\sum_{t\in\tau_j}\min\!\big(\varrho_{j,t}\hat A_j,\,\mathrm{clip}(\varrho_{j,t},1{-}\varepsilon_\ell,1{+}\varepsilon_h)\hat A_j\big),\\
  \varrho_{j,t}&=\frac{\pi_\theta(o_{j,t}\mid o_{j,<t})}{\pi_{\theta_\text{old}}(o_{j,t}\mid o_{j,<t})},
  \end{split}
  \label{eq:obj}
\end{equation}
where $o_j$ is the token sequence of run $j$, $t\in\tau_j$ ranges over its testbench tokens only, and $N=\sum_{j\in\mathcal{B}}|\tau_j|$: the prompt and the coverage reports are simulator inputs and never enter the loss.
The token-level normalization keeps long testbenches, e.g., of wide datapaths, from being down-weighted, and the asymmetric clip ($\varepsilon_h>\varepsilon_\ell$) keeps exploration of rare stimulus patterns alive.
Dynamic sampling drops designs whose runs all receive the same reward, which removes saturated designs from the batch.
We use no KL penalty: the reward is measured by the simulator and cannot be raised by text.
Algorithm~\ref{alg:step} summarizes one training step.

\begin{algorithm}[t]
\caption{One \sys{} training step}
\label{alg:step}
\small
\begin{algorithmic}[1]
\Require policy $\pi_\theta$; batch $\mathcal{D}_B$ of $B$ designs; tree sizes $M,L,K$
\For{each design $d\in\mathcal{D}_B$}
  \State $\mathcal{T}_d\gets$ $M$ closure runs from $x_d$, simulator in the loop
  \For{$l=1,\dots,L$}
    \State select $K$ stalled iterations of $\mathcal{T}_d$ \Comment{Eq.~\eqref{eq:stall}}
    \State branch each: new testbench from $S_n$
  \EndFor
  \State $r_j\gets r(\tau_\star^{(j)})$ for the $M{+}LK$ leaves \Comment{Eq.~\eqref{eq:reward}}
  \State $\hat A_j\gets$ tree-normalized $r_j$ \Comment{Eq.~\eqref{eq:z}}
\EndFor
\State drop designs with $\varsigma_d=0$; DAPO update on all runs, testbench tokens only \Comment{Eq.~\eqref{eq:obj}}
\end{algorithmic}
\end{algorithm}

\subsection{Training Designs and Leakage Control}
\label{sec:data}

Training designs come from the RL split of CodeV-R1~\cite{zhu2025codevr1}, which contains no evaluation design.
Small designs saturate: every closure run reaches full coverage and, by Eq.~\eqref{eq:z}, carries no gradient.
We therefore keep the 928 largest of 1,400 candidate designs, measured by the number of coverage points the grader instruments, and hold out a further 63 for validation.
Training designs are deduplicated against the evaluation benchmark, and any design that duplicates or closely copies an evaluation design is removed. No evaluation design, coverage target or testbench score is used in training, validation, checkpoint selection or reward design; the evaluation benchmark (Section~\ref{sec:setup}) is used only for the final evaluation.

\section{Experimental Setup}
\label{sec:setup}
The grader of Section~\ref{sec:grader} uses Cadence Xcelium for simulation and IMC for coverage, following the original CVDP-ECov protocol~\cite{zhang2026llm4cov,chorus2026}.
The same flow computes the training reward and the evaluation metrics, so the policy optimizes exactly the coverage it is evaluated on, and all numbers are directly comparable to published results.

We evaluate on CVDP-ECov~\cite{pinckney2025cvdp,zhang2026llm4cov} (83 designs), where a design counts as passed when its coverage reaches the per-design target $\gamma_d$, with three agentic rounds and $n{=}5$ samples per design.

We apply \sys{} on top of open-weight models of up to 30B parameters, for which RL training is affordable, and compare each against its base model.
The base models span four training lineages, general instruction-tuned, code-specialized, RTL-specialized and testbench-specialized, all built on Qwen backbones; other model families are left to future work.
CHORUS~\cite{chorus2026} is orthogonal to \sys{}, but it has released neither code nor weights, so it can neither be replicated nor serve as a base model for \sys{}; we report its published numbers only.

Table~\ref{tab:train} lists the training configuration.
The 928 training designs are deduplicated against the full CVDP benchmark, including all 83 CVDP-ECov designs, so no evaluation design or near-copy of one is seen during training.
Each step processes 4 designs, i.e., 88 closure runs, and two epochs over the 928 designs give 464 steps and at most ${\approx}122$k simulations, fewer than the 420k simulator calls LLM4Cov spends on generating its supervised data~\cite{zhang2026llm4cov}.

\begin{table}[t]
\centering
\caption{Training configuration of \sys{}.}
\label{tab:train}
\footnotesize
\setlength{\tabcolsep}{4pt}
\begin{tabular}{@{}ll@{}}
\toprule
Setting & Value \\
\midrule
Training designs & 928 CodeV-R1 RL designs, dedup.\ vs.\ CVDP \\
Validation designs & 63 \\
Designs per step & 4 (88 closure runs) \\
Steps per epoch / epochs & 232 / 2 (464 steps) \\
Closure tree $M$, $L$, $K$ & 10, 2, 6 (22 runs, ${\le}66$ simulations) \\
Refinement rounds $T$ & 3 \\
Stall tolerance $\delta$ & 0.01 \\
Reward threshold $\gamma$ & 0.9 \\
Policy update & DAPO, $\varepsilon_\ell{=}0.2$, $\varepsilon_h{=}0.28$, no KL \\
Optimizer & AdamW, learning rate $2{\times}10^{-6}$ \\
Adapter & LoRA $r{=}16$, $\alpha{=}32$, no dropout, all proj. \\
Max prompt / response & 3{,}500 / 12{,}288 tokens \\
Simulator & Cadence Xcelium + IMC \\
Hardware & 4$\times$ NVIDIA L4, 14 days \\
\bottomrule
\end{tabular}
\end{table}

Following~\cite{zhang2026llm4cov}, each design is attempted $n{=}5$ times with temperature 0.7 and top-p 0.8, and each attempt is a closure run of up to three testbenches whose last testbench is graded.
Pass@1 is the fraction of attempts whose coverage reaches $\gamma_d$, and Cov@1 is the mean overall coverage, with failed attempts counted as zero; both are averaged over the 83 designs.

\begin{table}[t]
\centering
\caption{Main results on CVDP-ECov, agentic evaluation with three rounds (83 designs, Pass@1 and Cov@1 in \%, $n{=}5$). P@1/C@1: Pass@1/Cov@1, all measured with the original Cadence IMC protocol. Base-model numbers are reported in~\cite{zhang2026llm4cov,chorus2026}; ``+\,\sys{}'' applies \sys{} on top of each base model. $^\dagger$Code and weights not released, so \sys{} cannot be applied on top of it; published numbers only.}
\label{tab:main}
\footnotesize
\setlength{\tabcolsep}{2.6pt}
\begin{tabular}{@{}lccccccc@{}}
\toprule
 & & \multicolumn{2}{c}{Base model} & \multicolumn{2}{c}{+\,\sys{}} & \multicolumn{2}{c}{$\Delta$} \\
\cmidrule(lr){3-4}\cmidrule(lr){5-6}\cmidrule(l){7-8}
Model & Size & P@1 & C@1 & P@1 & C@1 & P@1 & C@1 \\
\midrule
\multicolumn{8}{@{}l}{\emph{General and coding}} \\
Qwen3-30B-A3B & 30B & 50.6 & 68.0 & \textbf{54.2} & \textbf{73.2} & +3.6 & +5.2 \\
Qwen3-Coder-30B-A3B & 30B & 63.9 & 79.9 & \textbf{67.2} & \textbf{83.7} & +3.3 & +3.8 \\
Qwen2.5-Coder-7B & 7B & 20.5 & 34.4 & \textbf{26.0} & \textbf{38.9} & +5.5 & +4.5 \\
\midrule
\multicolumn{8}{@{}l}{\emph{Hardware}} \\
VeriCoder-Qwen2.5 & 14B & 28.2 & 47.9 & \textbf{35.9} & \textbf{52.4} & +7.7 & +4.5 \\
CodeV-R1-RL-Qwen & 7B & 29.9 & 55.5 & \textbf{36.9} & \textbf{61.2} & +7.0 & +5.7 \\
VeriReason-Qwen2.5 & 7B & 15.9 & 26.4 & \textbf{24.3} & \textbf{33.9} & +8.4 & +7.5 \\
\midrule
\multicolumn{8}{@{}l}{\emph{Testbench}} \\
Qwen3-4B (base) & 4B & 28.4 & 48.5 & \textbf{38.8} & \textbf{59.1} & +10.4 & +10.6 \\
LLM4Cov~\cite{zhang2026llm4cov} & 4B & 69.2 & 90.4 & \textbf{76.4} & \textbf{92.1} & +7.2 & +1.7 \\
\midrule
CHORUS$^\dagger$~\cite{chorus2026} & 4B & 88.0 & 96.0 & -- & -- & -- & -- \\
\bottomrule
\end{tabular}
\end{table}

\begin{table}[t]
\centering
\caption{Branching rule ablation on LLM4Cov~\cite{zhang2026llm4cov} (base: 69.2 / 90.4). Same reward, DAPO update and simulation budget per design; only the choice of branch points differs. CVDP-ECov, agentic, Cadence IMC, in \%.}
\label{tab:ablation}
\footnotesize
\setlength{\tabcolsep}{4pt}
\begin{tabular}{@{}lcc@{}}
\toprule
Branch points & Pass@1 & Cov@1 \\
\midrule
None (flat runs) & 71.6 & 90.8 \\
Random~\cite{ji2025treegrpo} & 73.3 & 91.3 \\
Token entropy~\cite{zong2026at2po} & 73.7 & 91.4 \\
Lowest coverage & 74.5 & 91.7 \\
\textbf{Coverage stall (ours)} & \textbf{76.4} & \textbf{92.1} \\
\bottomrule
\end{tabular}
\end{table}

\begin{table}[t]
\centering
\caption{Credit assignment ablation on LLM4Cov~\cite{zhang2026llm4cov} (base: 69.2 / 90.4). Same reward, DAPO update and simulation budget per design; branch points and advantage are varied independently. CVDP-ECov, agentic, Cadence IMC, in \%.}
\label{tab:credit}
\footnotesize
\setlength{\tabcolsep}{4pt}
\begin{tabular}{@{}llcc@{}}
\toprule
Branch points & Advantage & Pass@1 & Cov@1 \\
\midrule
None (flat runs) & Group-relative & 71.6 & 90.8 \\
\midrule
Random & Per-run & 70.8 & 89.8 \\
Random & Tree-normalized & 73.3 & 91.3 \\
\midrule
Coverage stall & Per-run & 72.3 & 90.8 \\
Coverage stall & Intra+inter-tree~\cite{ji2025treegrpo} & 74.5 & 91.2 \\
\textbf{Coverage stall} & \textbf{Tree-normalized} & \textbf{76.4} & \textbf{92.1} \\
\bottomrule
\end{tabular}
\end{table}

\begin{table}[t]
\centering
\caption{Pass@1 of LLM4Cov\,+\,\sys{} by design family on CVDP-ECov (agentic, Cadence IMC, $n{=}5$ attempts per design, in \%).}
\label{tab:family}
\footnotesize
\setlength{\tabcolsep}{4pt}
\begin{tabular}{@{}lcc@{}}
\toprule
Design family & Designs & Pass@1 \\
\midrule
DSP / ML / image & 11 & 94.5 \\
Memory / cache / buffer & 13 & 92.3 \\
Bus / interface / CDC & 14 & 84.3 \\
Encoding / crypto / bit manipulation & 17 & 74.1 \\
Control / FSM / arbiter & 15 & 72.0 \\
Arithmetic & 13 & 44.6 \\
\midrule
All & 83 & 76.4 \\
\bottomrule
\end{tabular}
\end{table}

\section{Results}
\label{sec:results}

\subsection{Main Results}
Table~\ref{tab:main} shows that \sys{} improves every base model on both metrics: Pass@1 rises by 3.3 to 10.4 points (6.6 on average) and Cov@1 by 1.7 to 10.6 points (5.4 on average).
The gains are largest for models that start far from closure, i.e., the untuned Qwen3-4B (+10.4) and the RTL-specialized models (+7.7 on average), whose RTL knowledge is not yet tied to coverage feedback.
On the strongest base, LLM4Cov, \sys{} raises Pass@1 from 69.2\% to 76.4\% and Cov@1 to 92.1\%, ahead of every general-purpose and code model up to 30B.
The 30B models gain least (+3.3 and +3.6), as they already refine reasonably from the coverage report.
CHORUS reports higher numbers by training three RL experts and consolidating them through merging or distillation, at about 325 H100 GPU-hours; \sys{} is a single RL run and is orthogonal to such consolidation.

\subsection{Results by Design Family}
Table~\ref{tab:family} groups the 83 designs into six families by function.
\sys{} closes DSP, ML and image designs (94.5\%) and memory, cache and buffer designs (92.3\%) most reliably, followed by bus, interface and CDC logic (84.3\%).
Encoding and control designs reach 74.1\% and 72.0\%, and arithmetic designs remain the hardest at 44.6\%: their remaining holes are typically operand-specific corner cases, e.g., overflow, carry chains and divider remainders, which require exact input values rather than longer stimulus sequences.

\subsection{Branching Rule}
Table~\ref{tab:ablation} isolates the branching rule on LLM4Cov at a fixed simulation budget.
RL alone, with independent closure runs, raises Pass@1 from 69.2\% to 71.6\%, and branching at random adds 1.7 points by reusing shared prefixes.
Branching on token entropy or on the lowest coverage helps further, by 0.4 and 1.2 points over random, but stall-guided branching is best, 4.8 points above flat runs and 1.9 points above lowest-coverage branching.
A low-coverage iteration that is still rising needs no alternative, and a confident policy can still stall, whereas a stalled iteration is exactly where an alternative refinement is informative.
Cov@1 varies less (90.8\% to 92.1\%) because LLM4Cov already covers most bins; the differences concentrate on the designs near their target, which Pass@1 captures.

\subsection{Credit Assignment}
Table~\ref{tab:credit} varies the advantage on random and stall-guided trees, with the same simulation budget and DAPO update.
\emph{Per-run} credit uses the same normalization over the $M{+}LK$ runs of a design but updates each testbench only with the advantage of the run that generated it, as if every branch were an independent episode started from the stalled state; a shared testbench is therefore not re-credited by the runs that refine it.
\emph{Intra+inter-tree} credit follows Tree-GRPO~\cite{ji2025treegrpo}, treating each of the $M$ root runs as a tree and summing the run's advantage within its tree and across all trees.
The two components compound: stall-guided branching adds 1.5 Pass@1 points over random branching under per-run credit but 3.1 points under tree-normalized credit, and tree-normalized credit adds 2.5 points over per-run credit on random trees but 4.1 points on stall-guided trees (76.4\% vs.\ 72.3\%).
It also outperforms intra+inter-tree credit by 1.9 points, and per-run credit on random trees falls slightly below flat runs (70.8\% vs.\ 71.6\%).
A stall branch writes an alternative refinement for the same coverage report, and only when the shared testbenches are credited with the outcomes of both runs does this comparison update the testbenches that led to the stall.
Intra+inter-tree credit also credits shared testbenches but normalizes within each root run's tree; with $M{+}LK{=}22$ runs spread over $M{=}10$ trees, most trees hold one to three runs, so the intra-tree term is estimated from very few samples and adds noise.

\subsection{Training Cost}
Fig.~\ref{fig:time} breaks down the wall-clock time of training.
Testbench generation takes 84.7\% of the time, gradient updates 5.3\%, simulation with coverage collection 4.1\% and validation 3.7\%; log-probability recomputation, startup and checkpointing take the remaining 2.2\%.
Since generation dominates, the tree saves time as well as simulations: a branch inherits its closure state verbatim and generates and simulates only the iterations after its branch point, so the $LK{=}12$ branches of a tree cost less than 12 full closure runs.
Table~\ref{tab:cost} compares the training cost with prior testbench models.
\sys{} is a single RL run on commodity NVIDIA L4 GPUs, which have about one sixth of the peak BF16 throughput of the H100 GPUs used by CHORUS, and it uses fewer simulations than LLM4Cov spends on generating its supervised data alone.
CHORUS and \sys{} on LLM4Cov both start from LLM4Cov checkpoints, so their costs add to the LLM4Cov row.

\begin{table}[t]
\centering
\caption{Training cost of testbench models. GPU-hours are reported on the GPUs each work used, without conversion. n/r: not reported.}
\label{tab:cost}
\footnotesize
\setlength{\tabcolsep}{3pt}
\begin{tabular}{@{}llccc@{}}
\toprule
Method & Training & GPUs & GPU-h & Simulations \\
\midrule
LLM4Cov~\cite{zhang2026llm4cov} & 3-stage SFT & 8$\times$A100 & 72 & 420k$^\ast$ \\
CHORUS~\cite{chorus2026} & 3 RL experts + distill. & 2$\times$H100 & ${\approx}325$ & n/r \\
\sys{} & 1 RL run & 4$\times$L4 & 1{,}344 & ${\le}122$k \\
\bottomrule
\end{tabular}\\[2pt]
{\scriptsize $^\ast$Simulator calls for generating supervised data; teacher inference not included.}
\end{table}

\definecolor{tgen}{RGB}{58,96,160}
\definecolor{tgrad}{RGB}{228,140,72}
\definecolor{tsim}{RGB}{96,160,120}
\definecolor{tval}{RGB}{150,110,180}
\definecolor{toth}{RGB}{170,170,170}
\begin{figure}[t]
\centering
\begin{tikzpicture}[font=\footnotesize]
  \def\R{1.20} \def\r{0.74}
  \def\slice#1#2#3{%
    \fill[#1, draw=white, line width=0.9pt] (#2:\R) arc[start angle=#2, end angle=#3, radius=\R]
      -- (#3:\r) arc[start angle=#3, end angle=#2, radius=\r] -- cycle;}
  \slice{tgen}{90}{-214.92}
  \slice{tgrad}{-214.92}{-234.00}
  \slice{tsim}{-234.00}{-248.76}
  \slice{tval}{-248.76}{-262.08}
  \slice{toth}{-262.08}{-270.00}
  \node[align=center, font=\small] at (0,0) {\textbf{84.7\%}\\[-1pt]{\scriptsize generation}};
  \begin{scope}[shift={(1.75,0.78)}]
    \foreach \c/\t/\v [count=\i from 0] in
      {tgen/Testbench generation/84.7, tgrad/Gradient update/5.3, tsim/Simulation/4.1,
       tval/Validation/3.7, toth/Other/2.2} {
      \fill[\c] (0,-0.39*\i-0.09) rectangle ++(0.18,0.18);
      \node[anchor=west, inner sep=0pt] at (0.3,-0.39*\i) {\t};
      \node[anchor=east, inner sep=0pt] at (4.05,-0.39*\i) {\v\%};
    }
  \end{scope}
\end{tikzpicture}
\caption{Average share of training wall-clock time. Testbench generation by the policy dominates.}
\label{fig:time}
\end{figure}
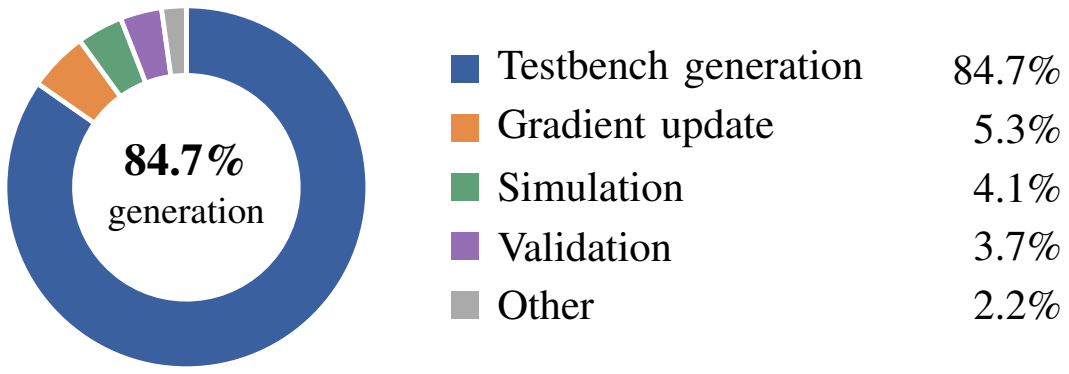

\section{Discussion}
\label{sec:discussion}

Stall-guided branching requires only an iterative loop whose tool reports progress, and many EDA flows have this structure.
In timing closure, a stalled iteration is one whose worst and total negative slack do not improve; in PPA optimization loops such as PRISM~\cite{abdollahi2026prism}, one whose power or area does not decrease; and in formal verification, one that proves no new property and finds no new counterexample.
In each case the tool report, not the model, identifies where an alternative step is informative, and tree-relative credit attributes the outcome to the shared steps that led there.
Applying \sys{} to such a loop requires replacing only the grader and the stall test; the rollout tree, the advantage and the policy update stay unchanged.

The branching signal is also free.
Every simulation already produces a coverage report, so the stall test adds no model call, no value estimate and no entropy computation, and it cannot be gamed by the policy, which influences coverage only through the stimulus it writes.
Because \sys{} changes how RL rollouts are collected rather than which model is trained, it composes with existing pipelines: supervised curricula such as LLM4Cov provide the initial policy, as in the strongest result of Table~\ref{tab:main}, and multi-expert consolidation such as CHORUS could use stall-guided trees in the RL stage of each expert.

\section{Conclusion}
\label{sec:conclusion}

\sys{} spends the simulation budget of RL training where coverage closure stalls: it branches closure runs at the iterations whose coverage report shows no progress, and credits shared testbenches by normalizing rewards over all closure runs of a design.
The tree costs at most 66 simulations per training design and is discarded after training, so inference cost is unchanged.
Applied on top of eight open models of up to 30B parameters, \sys{} improves every model on CVDP-ECov, by 6.6 Pass@1 and 5.4 Cov@1 points on average, and raises the strongest 4B testbench model from 69.2\% to 76.4\% Pass@1.
At an equal simulation budget, stall-guided branching outperforms independent runs by 4.8 points and the best alternative branching rule by 1.9 points, tree-relative credit outperforms per-run credit by 4.1 points, and each component is worth more in the presence of the other.
The coverage report that verification already produces is thus a stronger signal for allocating RL rollouts than the trajectory or the model's own uncertainty.
Natural next steps are extending \sys{} to further model families, to functional coverage, and to other EDA closure loops such as timing closure.

\bibliographystyle{IEEEtran}
\bibliography{StimForge_refs}

\begin{thebibliography}{10}
\providecommand{\url}[1]{#1}
\csname url@samestyle\endcsname
\providecommand{\newblock}{\relax}
\providecommand{\bibinfo}[2]{#2}
\providecommand{\BIBentrySTDinterwordspacing}{\spaceskip=0pt\relax}
\providecommand{\BIBentryALTinterwordstretchfactor}{4}
\providecommand{\BIBentryALTinterwordspacing}{\spaceskip=\fontdimen2\font plus
\BIBentryALTinterwordstretchfactor\fontdimen3\font minus \fontdimen4\font\relax}
\providecommand{\BIBforeignlanguage}[2]{{%
\expandafter\ifx\csname l@#1\endcsname\relax
\typeout{** WARNING: IEEEtran.bst: No hyphenation pattern has been}%
\typeout{** loaded for the language `#1'. Using the pattern for}%
\typeout{** the default language instead.}%
\else
\language=\csname l@#1\endcsname
\fi
#2}}
\providecommand{\BIBdecl}{\relax}
\BIBdecl

\bibitem{fine2003cdg}
S.~Fine and A.~Ziv, ``Coverage directed test generation for functional verification using {Bayesian} networks,'' in \emph{Proc. ACM/IEEE Design Automation Conference (DAC)}, 2003, pp. 286--291.

\bibitem{ioannides2012cdg}
C.~Ioannides and K.~I. Eder, ``Coverage-directed test generation automated by machine learning -- a review,'' \emph{ACM Transactions on Design Automation of Electronic Systems}, vol.~17, no.~1, 2012.

\bibitem{liu2024rtlcoder}
S.~Liu, W.~Fang, Y.~Lu, J.~Wang, Q.~Zhang, H.~Zhang, and Z.~Xie, ``{RTLCoder}: Fully open-source and efficient {LLM}-assisted {RTL} code generation technique,'' \emph{IEEE Transactions on Computer-Aided Design of Integrated Circuits and Systems}, 2025.

\bibitem{zhao2024codev}
Y.~Zhao, D.~Huang, C.~Li, P.~Jin \emph{et~al.}, ``{CodeV}: Empowering {LLMs} with {HDL} generation through multi-level summarization,'' \emph{arXiv preprint arXiv:2407.10424}, 2024.

\bibitem{zhu2025codevr1}
Y.~Zhu \emph{et~al.}, ``{QiMeng-CodeV-R1}: Reasoning-enhanced {Verilog} generation,'' in \emph{Advances in Neural Information Processing Systems (NeurIPS)}, 2025.

\bibitem{ho2025verilogcoder}
C.-T. Ho, H.~Ren, and B.~Khailany, ``{VerilogCoder}: Autonomous {Verilog} coding agents with graph-based planning and abstract syntax tree ({AST})-based waveform tracing tool,'' in \emph{Proc. AAAI Conference on Artificial Intelligence}, 2025.

\bibitem{zhao2024mage}
Y.~Zhao, H.~Zhang, H.~Huang, Z.~Yu, and J.~Zhao, ``{MAGE}: A multi-agent engine for automated {RTL} code generation,'' \emph{arXiv preprint arXiv:2412.07822}, 2024.

\bibitem{abdollahi2026hdlforge}
A.~Abdollahi, N.~Ashrafi, S.~Shokoufa, M.~Kamal, and M.~Pedram, ``{HDLFORGE}: A two-stage multi-agent framework for efficient {Verilog} code generation with adaptive model escalation,'' in \emph{NeurIPS Workshop on AI for Chip Design}, 2026.

\bibitem{fang2023masterrtl}
W.~Fang \emph{et~al.}, ``{MasterRTL}: A pre-synthesis {PPA} estimation framework for any {RTL} design,'' in \emph{Proc. IEEE/ACM International Conference on Computer-Aided Design (ICCAD)}, 2023.

\bibitem{abdollahi2026rocketppa}
A.~Abdollahi, M.~Kamal, and M.~Pedram, ``Unified {LLM} model for power, performance, and area prediction from hardware code,'' in \emph{Proc. Conference on Machine Learning and Systems (MLSys)}, 2026.

\bibitem{fang2024assertllm}
W.~Fang, M.~Li, M.~Li, Z.~Yan, S.~Liu, H.~Zhang, and Z.~Xie, ``{AssertLLM}: Generating and evaluating hardware verification assertions from design specifications via multi-{LLMs},'' \emph{arXiv preprint arXiv:2402.00386}, 2024.

\bibitem{qiu2024autobench}
R.~Qiu, G.~L. Zhang, R.~Drechsler, U.~Schlichtmann, and B.~Li, ``{AutoBench}: Automatic testbench generation and evaluation using {LLMs} for {HDL} design,'' \emph{arXiv preprint arXiv:2407.03891}, 2024.

\bibitem{zhang2023llm4dv}
Z.~Zhang, B.~Szekely, P.~Gimenes, G.~Chadwick, H.~McNally, J.~Cheng, R.~Mullins, and Y.~Zhao, ``{LLM4DV}: Using large language models for hardware test stimuli generation,'' \emph{arXiv preprint arXiv:2310.04535}, 2023.

\bibitem{ma2024verilogreader}
R.~Ma, Y.~Yang, Z.~Liu, J.~Zhang, M.~Li, J.~Huang \emph{et~al.}, ``{VerilogReader}: {LLM}-aided hardware test generation,'' \emph{arXiv preprint arXiv:2406.04373}, 2024.

\bibitem{zhang2026llm4cov}
H.~Zhang, Z.~Yu, C.-T. Ho, H.~Ren, B.~Khailany, and J.~Zhao, ``{LLM4Cov}: Execution-aware agentic learning for high-coverage testbench generation,'' \emph{arXiv preprint arXiv:2602.16953}, 2026.

\bibitem{nadimi2025tbnottb}
B.~Nadimi, K.~Filom, D.~Chen, and H.~Zheng, ``{TB} or not {TB}: Coverage-driven direct preference optimization for {Verilog} stimulus generation,'' \emph{arXiv preprint arXiv:2511.15767}, 2025.

\bibitem{chorus2026}
H.~Zhang, S.~Lu, Z.~Yu, B.~Khailany, and J.~Zhao, ``{CHORUS}: Complementary experts for high-coverage testbench stimulus generation,'' \emph{arXiv preprint arXiv:2608.10090}, 2026.

\bibitem{ashrafi2026mutation}
N.~Ashrafi and R.~Daneshjou, ``From mutation to medication: Characterizing failures of clinical {LLMs} to respect genomic resistance,'' \emph{arXiv preprint arXiv:2611.19339}, 2026.

\bibitem{shao2024deepseekmath}
Z.~Shao, P.~Wang, Q.~Zhu, R.~Xu \emph{et~al.}, ``{DeepSeekMath}: Pushing the limits of mathematical reasoning in open language models,'' \emph{arXiv preprint arXiv:2402.03300}, 2024.

\bibitem{ji2025treegrpo}
Y.~Ji \emph{et~al.}, ``Tree search for {LLM} agent reinforcement learning,'' in \emph{International Conference on Learning Representations (ICLR)}, 2026.

\bibitem{zong2026at2po}
Z.~Zong, D.~Chen, Y.~Li, Q.~Yi, B.~Zhou, C.~Li, B.~Qian, P.~Chen, and J.~Jiang, ``{AT$^2$PO}: Agentic turn-based policy optimization via tree search,'' \emph{arXiv preprint arXiv:2601.04767}, 2026.

\bibitem{pinckney2025cvdp}
N.~Pinckney \emph{et~al.}, ``Comprehensive {Verilog} design problems: A next-generation benchmark dataset for evaluating large language models and agents on {RTL} design and verification,'' \emph{arXiv preprint arXiv:2506.14074}, 2025.

\bibitem{liu2023verilogeval}
M.~Liu, N.~Pinckney, B.~Khailany, and H.~Ren, ``{VerilogEval}: Evaluating large language models for {Verilog} code generation,'' in \emph{Proc. IEEE/ACM International Conference on Computer-Aided Design (ICCAD)}, 2023.

\bibitem{lu2024rtllm}
Y.~Lu, S.~Liu, Q.~Zhang, and Z.~Xie, ``{RTLLM}: An open-source benchmark for design {RTL} generation with large language model,'' in \emph{Proc. Asia and South Pacific Design Automation Conference (ASP-DAC)}, 2024.

\bibitem{cui2024origen}
F.~Cui \emph{et~al.}, ``{OriGen}: Enhancing {RTL} code generation with code-to-code augmentation and self-reflection,'' in \emph{Proc. IEEE/ACM International Conference on Computer-Aided Design (ICCAD)}, 2024.

\bibitem{liu2025craftrtl}
M.~Liu \emph{et~al.}, ``{CraftRTL}: High-quality synthetic data generation for {Verilog} code models with correct-by-construction non-textual representations and targeted code repair,'' in \emph{Proc. International Conference on Learning Representations (ICLR)}, 2025.

\bibitem{wang2025verireason}
Y.~Wang, G.~Sun, W.~Ye, G.~Qu \emph{et~al.}, ``{VeriReason}: Reinforcement learning with testbench feedback for reasoning-enhanced {Verilog} generation,'' \emph{arXiv preprint arXiv:2505.11849}, 2025.

\bibitem{abdollahi2026timingllm}
A.~Abdollahi, N.~Ashrafi, M.~Kamal, and M.~Pedram, ``{TimingLLM}: A two-stage retrieval-augmented framework for pre-synthesis timing prediction from {Verilog},'' in \emph{Proc. IEEE International Conference on LLM-Aided Design (ICLAD)}, 2026.

\bibitem{hu2024uvllm}
Y.~Hu, J.~Ye, K.~Xu, J.~Sun, S.~Zhang, X.~Jiao \emph{et~al.}, ``{UVLLM}: An automated universal {RTL} verification framework using {LLMs},'' \emph{arXiv preprint arXiv:2411.16238}, 2024.

\bibitem{azizi2026sharp}
S.~Azizi, A.~Fayyazi, P.~Razmara, E.~B. Potraghloo, S.~Kundu, and M.~Pedram, ``The sharp directions are against you: Curvature analysis of activation steering,'' in \emph{Advances in Neural Information Processing Systems (NeurIPS)}, 2026.

\bibitem{guo2025deepseekr1}
D.~Guo \emph{et~al.}, ``{DeepSeek-R1} incentivizes reasoning in {LLMs} through reinforcement learning,'' \emph{Nature}, vol. 645, 2025.

\bibitem{yu2025dapo}
Q.~Yu \emph{et~al.}, ``{DAPO}: An open-source {LLM} reinforcement learning system at scale,'' \emph{arXiv preprint arXiv:2503.14476}, 2025.

\bibitem{hou2025treerl}
Z.~Hou, Z.~Hu, Y.~Li, R.~Lu, J.~Tang, and Y.~Dong, ``{TreeRL}: {LLM} reinforcement learning with on-policy tree search,'' \emph{arXiv preprint arXiv:2506.11902}, 2025.

\bibitem{dong2025arpo}
G.~Dong, H.~Mao, K.~Ma, L.~Bao, Y.~Chen, Z.~Wang \emph{et~al.}, ``Agentic reinforced policy optimization,'' \emph{arXiv preprint arXiv:2507.19849}, 2025.

\bibitem{abdollahi2026prism}
A.~Abdollahi, N.~Ashrafi, M.~Kamal, and M.~Pedram, ``{PRISM}: Preference-based reward and uncertainty-integrated synthesis minimization for {RTL} {PPA} optimization,'' \emph{arXiv preprint arXiv:2611.11051}, 2026.

\end{thebibliography}

\end{document}